\documentclass[final,5p,times,twocolumn]{elsarticle}
\usepackage[T1]{fontenc}
\usepackage{amsmath,amssymb,booktabs,graphicx,siunitx,array,threeparttable,microtype}
\usepackage{float}
\usepackage[hidelinks]{hyperref}
\usepackage{xcolor}
\graphicspath{{figures/}}
\biboptions{sort&compress}
\begin{document}
\begin{frontmatter}
\title{Quark--gluon fraction inference under generator variation}
\author[inst]{Iker Marginet Ballester}
\ead{iker.marginet@etu.univ-lyon1.fr}
\address[inst]{Universit\'{e} Claude Bernard Lyon 1, Lyon, France}
\begin{abstract}
Template fits to quark--gluon discriminants can yield biased flavour fractions after a change of parton-shower model. In public $14\,\mathrm{TeV}$ \textsc{Pythia}--\textsc{Herwig} jets, unmodified source score templates overestimate a 50\% quark mixture by 14.14 percentage points despite a target AUC of 0.801. Multiplicity ablation and truth-labelled transport reduce this bias. {On disjoint evaluation events at the same injected fraction, the mean absolute errors are 3.61 percentage points for a $p_{\rm T}^D$ likelihood and 14.92 for the five-feature score.} To test whether this ranking holds across three $13\,\mathrm{TeV}$ \textsc{Pythia} tune/shower transfers, we compare the estimators at a 50\% mixture. The $p_{\rm T}^D$-minus-score mean-absolute-error differences are $+3.58$, $-0.82$ and $+1.53$ percentage points. An exploratory central-tune-to-VINCIA transfer biases both estimates downward. {Only the first of the three conditional 95\% intervals excludes zero, favouring the score. Accounting for finite reference statistics improves coverage with small truth-labelled target templates.} {At the 50\% mixture the numerical rankings persist after jet-$p_{\rm T}$ restriction and class-conditional spectrum matching.} Observable rankings therefore depend on the simulation configuration, and a high AUC need not imply an accurate flavour-fraction estimate.
 \textcolor{black}{In an exploratory 13 TeV Pythia-to-Herwig transfer with 64,000 generated events and provisional recoil labels, the MAE at a 50\% mixture is 5.51 percentage points for $p_{\rm T}^D$ and 8.67 for the score (paired difference $-3.16$, 95\% interval $[-5.82,-1.03]$ percentage points). Calibrating class templates with two mixed target control samples of known composition reduces Central-to-VINCIA MAE from 15.14 to 1.49 percentage points for the score and from 17.64 to 1.57 for $p_{\rm T}^D$ at a 50\% mixture.}
\end{abstract}
\end{frontmatter}
\section{Introduction}
Quark--gluon taggers are often compared by the area under the receiver-operating-characteristic curve (AUC). A fraction measurement instead uses the shapes of quark- and gluon-conditional discriminator distributions. A source-trained classifier can retain substantial separation after a simulation change while a template fit assigns the wrong mixture composition. {Gambhir, LeBlanc and Zhou demonstrated this directly for quark fractions inferred with particle flow networks trained on \textsc{Pythia} and evaluated on \textsc{Herwig}~\cite{Gambhir2025}. Here we ask whether the advantage of a single-observable likelihood over a classifier-score fit survives a change of tune or shower.}

The generator dependence of quark/gluon observables has been studied systematically~\cite{Gras2017}; related work has investigated parton-shower variations in jet-substructure classifiers~\cite{Barnard2017} and the trade-off between tagging performance and resilience~\cite{Butter2023}. Template-based composition measurements, multi-observable approaches and experimental tagger calibration have likewise been developed~\cite{ShulhaBudkouski2020,Shulha2024,ATLAS2024}. {Metodiev and Thaler introduced jet topics to separate quark and gluon distributions using samples of different purity~\cite{MetodievThaler2018}. Komiske, Kryhin and Thaler used central and forward jets in CMS open data to extract the corresponding fractions~\cite{Komiske2022}. Here the quark fraction is known by construction, so the error from transferring labelled source templates can be measured directly.} We deliberately transfer unmodified source templates to simulated target mixtures, then use multiplicity diagnostics and matched-observable estimator controls to understand which assumptions dominate the error. Such unmodified transfer is a sensitivity test rather than a complete experimental generator-uncertainty treatment.

The analysis proceeds in two independent simulation settings. Public $14\,\mathrm{TeV}$ \textsc{Pythia}--\textsc{Herwig} events establish a sizable, fraction-dependent template bias and its association with constituent counts. A comparison of score, individual-observable and multi-observable estimators is validated on disjoint public event indices. A separate $13\,\mathrm{TeV}$ $Z(\to\mu^+\mu^-)+$jet sample then probes a \emph{prospectively specified} hypothesis about the relative robustness of the classifier score and $p_{\rm T}^D$ under three tune/shower transfers. We also include matching-source controls and an exploratory Central-to-VINCIA comparison. Finally, conditional finite-template studies quantify how the size of labelled reference samples affects interval coverage.

\section{Simulated samples and analysis design}\label{sec:samples}
\subsection{Operational jet definition}
The primary samples are the public EnergyFlow light-quark ($u,d,s$) and gluon datasets~\cite{Komiske2019,EFdatasetP,EFdatasetH}. They use \textsc{Pythia}\,8.226~\cite{Sjostrand2015} or \textsc{Herwig}\,7.1.4~\cite{Bellm2016,Bellm2017} to simulate the quark- and gluon-enriched $Z(\to\nu\bar\nu)+$parton processes. At $\sqrt{s}=14\,\mathrm{TeV}$, final-state non-neutrino particles are clustered with anti-$k_T$ jets of radius $R=0.4$. The benchmark restricts $500\le p_{\mathrm T}^{\mathrm{jet}}<550\,\mathrm{GeV}$ and $|y^{\mathrm{jet}}|<1.7$. No detector response, pileup measurement, or experimental truth-flavour assignment enters this analysis. The binary classes are generator/process-associated \emph{operational} labels; they are not universally observable quantum numbers at hadron level.

Each published generator dataset is divided into separately indexed files. Separate event samples are used for training, template construction and
evaluation. A confirmation run applies frozen classifier and transport settings to newly held-out files 8 and 9. A separate finite-template study evaluates files 10 and 11; the subsequent label-budget scan reuses those same two evaluation files. A further estimator-comparison study uses a separate source-trained classifier, source-frozen histogram bins and identical event draws for competing estimators. The original 100,000 events per generator define the training and source-template roles; an additional 100,000 events per generator, at disjoint public dataset indices, provide the frozen estimator-ranking check. The additional events are statistically separate but were generated with the same respective parton-shower models. Multiple random classifier seeds also reuse common underlying event distributions and therefore must not be counted as independent physics models.

\subsection{Features and classifier}
For constituents $i$ of a jet, $z_i=p_{{\rm T},i}/\sum_j p_{{\rm T},j}$ and $\Delta R_i$ is the rapidity--azimuth distance to the jet axis. The baseline histogram-gradient-boosted tree uses five high-level observables:
\begin{align}
 x&=(N_{\rm const},N_{\rm ch},m_J,G,p_{\rm T}^D),\\
 G&=\sum_i z_i\Delta R_i,\qquad p_{\rm T}^D=\sqrt{\sum_i z_i^2}.
\end{align}
Here $m_J$ is {the invariant mass of the summed constituent four-momenta}, $N_{\rm const}$ the particle count, and $N_{\rm ch}$ the charged-particle count. The no-explicit-count ablation retains $(m_J,G,p_{\rm T}^D)$. The retained observables can still be correlated with multiplicity.

We separate the performance metric $\mathrm{AUC}=P(S_{\rm q}>S_{\rm g})+\tfrac12 P(S_{\rm q}=S_{\rm g})$ from quantities needed for a mixture-fraction estimator. AUC is invariant under {strictly increasing transformations} of score and does not establish the transfer stability of either class-conditional score density.

\subsection{Independent tune/shower benchmark}\label{sec:generator}
A second dataset is generated specifically to test the portability of observable rankings. It uses \textsc{Pythia}\,8.312 and \textsc{FastJet}\,3.5.2~\cite{FastJet2012} at $\sqrt{s}=13\,\mathrm{TeV}$ with $pp\to Z(\to\mu^+\mu^-)+$jet hard processes ($qg\to Zq$ or $q\bar q\to Zg$), generator-associated light-quark/gluon labels, and no detector simulation. Anti-$k_T$ $R=0.4$ jets satisfy $250\le p_{\rm T}^{\rm jet}<650\,\mathrm{GeV}$, $|y^{\rm jet}|<1.7$, and a leading-jet recoil match $\Delta R<0.25$. The 52,000 selected jets comprise 6,500 quark and 6,500 gluon jets per configuration.

The four configurations are A14 central (\texttt{Tune:pp=21}, standard shower), A14 Var2+ (25), A14 Var2$-$ (26), and VINCIA (central tune 21, \texttt{PartonShowers:model=2}, \texttt{Vincia:tune=0})~\cite{Pythia83,ATLASA14,PythiaTunes,Fischer2016}. {All four cards explicitly set \texttt{PDF:pSet=13} after the tune selection. The jet inputs exclude all final-state muons and neutrinos, and particles with $p_{\rm T}\le10^{-6}\,\mathrm{GeV}$.} The two Var2 configurations vary the tune within the standard shower; the Var2+\,$\to$\,VINCIA comparison changes both tune and shower algorithm. The Central\,$\to$\,VINCIA comparison has the same A14 central-tune number on both sides, but VINCIA also has its own shower-tune settings. Hard events are generated independently for each configuration, without LHE pairing. The $13\,\mathrm{TeV}$ absolute errors are \emph{not pooled} with those of the public $14\,\mathrm{TeV}$ benchmark.

\section{Mixture likelihood and transfer diagnostics}\label{sec:methods}
\subsection{Binned composition likelihood}
Let $q_{G,b}=P(S\in b\mid Y=q,G)$ and $g_{G,b}=P(S\in b\mid Y=g,G)$ denote normalized score-template probabilities in bin $b$ for generator domain $G\in\{\mathrm S,\mathrm T\}$. A target mixture with true operational quark fraction $f_0$ has expected bin probabilities
\begin{equation}\label{eq:mixture}
 p_{{\rm T},b}(f_0)=f_0 q_{{\rm T},b}+(1-f_0)g_{{\rm T},b}.
\end{equation}
For target mixture counts $n_b$ and \emph{source} templates, the fitted fraction is
\begin{equation}\label{eq:likelihood}
 \widehat f_{\rm S}=\underset{0\le f\le1}{\arg\max}\;\sum_b n_b\log\!\left[f\widehat q_{{\rm S},b}+(1-f)\widehat g_{{\rm S},b}\right].
\end{equation}
In the infinite-mixture limit with fixed source shapes, $\widehat f_{\rm S}$ converges to a pseudo-true parameter
\begin{equation}\label{eq:pseudotrue}
 f^*_{\mathrm{T|S}}=\underset{0\le f\le1}{\arg\min}\;D_{\mathrm{KL}}\!\left(p_{\mathrm T}(f_0)\|p_{\mathrm S}(f)\right),
\end{equation}
where $p_{{\rm S},b}(f)=f q_{{\rm S},b}+(1-f)g_{{\rm S},b}$. For an interior optimum, the score equation reads
\begin{equation}\label{eq:score}
\sum_b p_{{\rm T},b}(f_0)\frac{q_{{\rm S},b}-g_{{\rm S},b}}{f^*_{\mathrm{T|S}}q_{{\rm S},b}+(1-f^*_{\mathrm{T|S}})g_{{\rm S},b}}=0.
\end{equation}
Under template misspecification, $f^*_{\mathrm{T|S}}$ may differ from $f_0$ even when classifier discrimination is unchanged.

{In the quantification literature, $f_0$ is the prevalence of a class in the target population~\cite{Forman2008}. Under label shift, class proportions can change while the class-conditional distributions stay fixed. Black-box shift estimation uses the source classifier's confusion matrix to recover target proportions~\cite{Lipton2018}. Garg et al. relate this moment-based estimator to maximum-likelihood label-shift estimation~\cite{Garg2020}. For the binned score used here, the relevant stability condition is $q_{\rm T,b}=q_{\rm S,b}$ and $g_{\rm T,b}=g_{\rm S,b}$ in every bin. With labelled target jets, we can check this condition separately for quarks and gluons.}

\subsection{First-order bias under misspecified templates}\label{sec:linear}
The source--target discrepancy can be connected analytically to the fitted fraction. Write $\Delta_b=q_{{\rm S},b}-g_{{\rm S},b}$ and $\delta_b=p_{{\rm T},b}(f_0)-p_{{\rm S},b}(f_0)$, with $\sum_b\delta_b=0$. Taylor-expanding the large-mixture score equation about the true fraction gives, when bin probabilities are positive and the fit lies away from its boundaries,
\begin{equation}\label{eq:biaslinear}
 f^*_{\mathrm{T|S}}-f_0\simeq
 \frac{\displaystyle\sum_b\frac{\delta_b\Delta_b}{p_{{\rm S},b}(f_0)}}
 {\displaystyle\sum_b\frac{\Delta_b^2}{p_{{\rm S},b}(f_0)}}.
\end{equation}
Bias is governed by the overlap of the template mismatch with the source-model quark--gluon separation, scaled by the local fraction-information curvature. Even a shift that preserves score ordering can have a large overlap. Equation~\eqref{eq:biaslinear} is {a first-order approximation for a misspecified likelihood~\cite{White1982}. It requires nonzero fraction information, i.e.\ distinguishable source templates.} It breaks down for severe mismatch, zero-probability support or a boundary solution, where the full constrained fit is required.

The decomposition also reveals a fundamental identifiability limit. If an unknown nuisance deformation of the two class templates can reproduce the effect of $\Delta f\,\Delta_b$, a single unlabelled target mixture alone cannot separate the nuisance from the change in flavour fraction. Additional calibration information, control regions or model restrictions are needed. Merely finding consistent results across several mixtures does not remove all shared nuisance directions.

\subsection{Representational controls and supervised transport}
The first diagnostic retrains the same broad classifier type without explicit constituent-count features. A second adds source-tuned, label-blind score noise to the full five-feature score to reduce its source-domain AUC to that of the no-count model. Matching the AUC in this way leaves differences in the ROC curves and cannot establish causality.

For target-labelled simulation, class-conditional importance weights in a count representation $z\in\{N_{\rm const},(N_{\rm const},N_{\rm ch})\}$ can be defined schematically as
\begin{equation}\label{eq:weight}
 w_c(z)\propto\frac{P_{\rm T}(z\mid c)}{P_{\rm S}(z\mid c)},\qquad c\in\{q,g\}.
\end{equation}
We construct the transported score templates from the weighted source events. Support checks and effective-sample-size requirements were fixed before evaluation on the confirmation files. We report the source-bias reduction and the source-\emph{excess}-bias reduction over the Pythia control separately. The procedure requires truth labels from target simulation, which are unavailable in ordinary experimental mixtures.

\subsection{What class-conditional transport can explain}\label{sec:decomp}
For class $c$, let $z=(N_{\rm const},N_{\rm ch})$ and $s$ be the classifier score. The difference of target and source class-conditional score densities has the exact decomposition
\begin{align}\label{eq:conditionaldecomp}
 p_{\rm T}(s|c)-p_{\rm S}(s|c)={}&
 \sum_z [p_{\rm T}(z|c)-p_{\rm S}(z|c)]p_{\rm S}(s|z,c)\notag\\
 &+\sum_z p_{\rm T}(z|c)[p_{\rm T}(s|z,c)-p_{\rm S}(s|z,c)].
\end{align}
The first term describes changed multiplicity composition at fixed source score response; the second contains within-multiplicity differences. Transport by Eq.~\eqref{eq:weight} addresses the first term to the extent that both domains have common support. It need not remove the second, while other conditional score-shape differences can remain. A shift in either class template can dominate the fraction bias, so we examine the quark and gluon templates separately.

\subsection{Finite-template intervals}
{The plug-in likelihood interval used as a baseline treats both template shapes as known.} The subsequent tests also use an approximate variance correction for finite template counts, schematically
\begin{equation}\label{eq:delta}
 \widehat{\mathrm{Var}}(\widehat f)\simeq H^{-2}(V_{\rm mix}+V_{\rm templ}),
\end{equation}
with $H$ the local negative log-likelihood curvature and $V_{\rm mix}$ and $V_{\rm templ}$ the respective score-variation contributions. This delta-method/Wald approximation differs from the profiled finite-template treatment of Barlow and Beeston~\cite{BarlowBeeston1993}. Observed nominal 95\% coverage means the proportion of pseudo-experiments whose resulting interval contains the injected $f_0$. The resulting coverage estimate applies to the event pools and resampling procedure used in the test.

\subsection{Joint finite-template profile and conditional testing}\label{sec:finiteprofile}
The label-budget study uses a delta-method uncertainty correction. {An alternative finite-template likelihood uses} mixture counts $n_b$ and class-template counts $k_{{\rm q},b},k_{{\rm g},b}$. Conditional on their totals $N,K_{\rm q},K_{\rm g}$, a joint multinomial model is
\begin{align}\label{eq:jointlike}
L(f,\mathbf q,\mathbf g)\propto{}&\prod_b[fq_b+(1-f)g_b]^{n_b}\notag\\[-1pt]
 &\times\prod_b q_b^{k_{{\rm q},b}}g_b^{k_{{\rm g},b}},
\end{align}
subject to $0\le f\le1$, $q_b,g_b\ge0$, and $\sum_bq_b=\sum_bg_b=1$. Profiling nuisance class templates gives $\ell_{\rm prof}(f)=\max_{\mathbf q,\mathbf g}\log L(f,\mathbf q,\mathbf g)$. A likelihood-ratio confidence set may be obtained by calibrating the statistic
\begin{equation}\label{eq:lrstat}
 T(f_0)=2[\ell_{\rm prof}(\widehat f)-\ell_{\rm prof}(f_0)]
\end{equation}
under the null via conditional template and mixture resampling. The chi-squared approximation is not assumed near nonregular parameter boundaries or when templates are sparse and poorly distinguishable. With flexible nuisance templates, even a fit that passes a bootstrap-calibrated goodness-of-fit test may yield the wrong fraction.

{This joint construction follows the finite-Monte-Carlo likelihood literature~\cite{BarlowBeeston1993,Dembinski2022}. The label-budget results in Sec.~\ref{sec:results} use the variance approximation in Eq.~\eqref{eq:delta}.}

\subsection{Observable-matched fraction estimators}\label{sec:obsmethods}
In a separate paired benchmark, we fit the classifier score and compare it with estimates from three jet observables: constituent multiplicity $N_{\rm const}$, the jet minor axis $\lambda_{\rm min}$, and $p_{\rm T}^D$. Each observable uses source-frozen quantile bins and pseudocount-smoothed quark/gluon templates. The bin-inversion estimator is
\begin{equation}
\widehat f_{j,b}=\frac{\widehat h_{j,b}-\widehat g_{j,b}}{\widehat q_{j,b}-\widehat g_{j,b}},\qquad
\widehat f_{\rm multi}=\frac{1}{|\mathcal B_*|}\sum_{(j,b)\in\mathcal B_*}\widehat f_{j,b},
\end{equation}
where $j$ runs over the three observables and $\mathcal B_*$ comprises eligible bins satisfying the pre-specified source-only separation and stability conditions. We use a bin-wise average motivated by Ref.~\cite{Shulha2024}, adapting its approach with {a minimum absolute class-bin probability difference of 0.004 and a minimum separation of two estimated standard errors. For each observable, we require at least two eligible bins, weight them equally and leave their estimates unclipped. We retain the averaging procedure but do not attempt to reproduce} the full model-uncertainty analysis.
We additionally fit a separate ordinary binned likelihood to each observable. {In the public-event implementation, the minor axis is the square root of the smaller eigenvalue of the $2\times2$ matrix of angular second moments, weighted by $z_i$. Rapidity offsets use the $p_{\rm T}$-weighted mean and azimuthal offsets are wrapped about the weighted circular mean.} Our primary control uses only $p_{\rm T}^D$. We also multiply the three marginal likelihoods to compare point estimates; correlations between observables on each jet preclude using this product directly for calibrated joint intervals.

The original conditional test consists of paired mixtures using the same source templates and pseudo-data draws. A subsequent evaluation holds the classifier, source event roles, bins, estimators and source-template budget fixed, adds distinct public event indices and draws three separately seeded source-template replicas (3,000 labels per class). Each target generator, injected quark fraction and replica has 200 mixtures of 1,000 jets. This gives 3,600 conditional pseudo-experiments in total, with no overlapping event indices between the original and added evaluation pools.

\subsection{Frozen cross-configuration comparison}\label{sec:frozen}
For each new generator configuration, {a seeded hash of each event identifier assigns it to training, template or evaluation with nominal probabilities 0.40, 0.30 and 0.30. The resulting sample sizes differ between classes.} A histogram-gradient-boosted classifier (150 boosting iterations, at most 15 leaves, learning rate 0.07, $L_2$ regularization 1) is fitted to the five observables in Sec.~\ref{sec:samples}; the second estimator uses $p_{\rm T}^D$ alone. Each fit uses 12 equal-frequency bins obtained from its {pooled quark and gluon source-template partition}, a half-count pseudocount, and the same constrained binned likelihood, Eq.~\eqref{eq:likelihood}. Thus the estimators share source budgets and pseudo-data jets, though their numerical bin boundaries differ. Each transfer is evaluated with 200 paired pseudo-mixtures of 1,000 accepted jets at $f_0\in\{0.25,0.50,0.75\}$.

{Each $13\,\mathrm{TeV}$ pseudo-mixture contains exactly $1000f_0$ quark jets, sampled without replacement within each class, whereas in the $14\,\mathrm{TeV}$ held-out estimator comparison the quark count is drawn from a binomial distribution. The additional fluctuation in the quark count affects the distribution of absolute errors in the 14 TeV comparison.}

The predeclared primary prediction is that the $p_{\rm T}^D$-only likelihood has smaller mean absolute fraction error than the five-feature score likelihood at $f_0=0.50$ for \emph{all three} transfers: Var2+\,$\to$\,VINCIA, Central\,$\to$\,Var2+, and Central\,$\to$\,Var2$-$. Let
\begin{equation}\label{eq:deltamae}
\Delta_{\rm MAE}=\operatorname{MAE}(\widehat f_{p_T^D})-\operatorname{MAE}(\widehat f_{\rm score}).
\end{equation}
The directional gate requires $\Delta_{\rm MAE}<0$ for each transfer; a stronger bootstrap-supported gate also requires each 95\% finite-pool interval's upper endpoint to be negative. Matching-generator controls are Central\,$\to$\,Central and Var2+\,$\to$\,Var2+. Each finite-pool bootstrap uses 120 resamples of the class-specific template and evaluation pools with 24 conditional mixtures per resample; intervals summarize event-pool fluctuations while keeping the classifier fixed. A later Central\,$\to$\,VINCIA analysis reuses the archived samples and the same fitting protocol, but was \emph{not} part of the original three-transfer gate.

\section{Results}\label{sec:results}
\subsection{Fraction-dependent bias under cross-shower transfer}
A score-based likelihood fit to constructed mixtures of 1,000 jets per pseudo-experiment shows a substantial error when \textsc{Pythia} source templates are applied to \textsc{Herwig}. At $f_0=0.50$, the pooled mean bias is $+0.14137$, compared with $-0.00677$ in the corresponding \textsc{Pythia} control. The same classifier has a test AUC of approximately 0.801 on \textsc{Herwig} versus 0.865 on \textsc{Pythia}. The source-template nominal-95\% plug-in intervals cover the injected fraction in 0\% of the \textsc{Herwig} pseudo-experiments at $f_0=0.50$, primarily reflecting systematic template mismatch rather than a failure of any uncertainty-width correction. Target-labelled \textsc{Herwig} templates give mean bias $+0.00011$; this \emph{oracle comparator} is not a label-free correction.

\begin{figure}[h]
\centering\includegraphics[width=.5\textwidth]{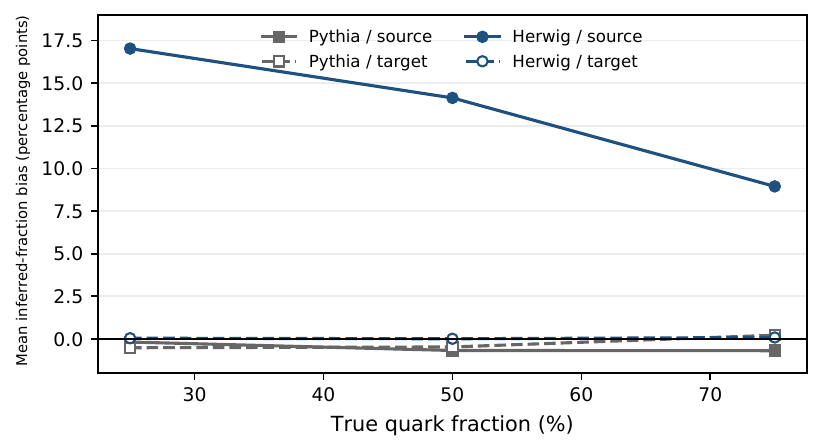}
\caption{Fraction dependence of mean source- and target-template mixture-fit bias in \textsc{Pythia} and \textsc{Herwig}. Each method--fraction aggregate contains 600 correlated toy/model-fold evaluations.}\label{fig:fraction}
\end{figure}

The dependence on the injected fraction is substantial (Table~\ref{tab:fraction}, Fig.~\ref{fig:fraction}): the mean \textsc{Herwig} source-template bias falls from $+0.17030$ at $f_0=0.25$ to $+0.08946$ at $f_0=0.75$. The inferred fraction is therefore approximately $0.4203$, $0.6414$ or $0.8395$ for the three constructed compositions. A single additive offset cannot be assumed to correct every mixture. The $+0.1414$ pooled estimate here and $+0.1432$ below come from \emph{different evaluation protocols}.

\begin{table}[h]
\caption{Pooled \textsc{Herwig} mean quark-fraction biases with \textsc{Pythia} source templates versus truth-labelled target templates (percentage points).}\label{tab:fraction}
\centering\begin{tabular}{rrr}\toprule
Injected $f_0$ & Source templates & Target templates\\\midrule
0.25 & $+17.03$ & $+0.04$\\
0.50 & $+14.14$ & $+0.01$\\
0.75 & $+8.95$ & $+0.09$\\
\bottomrule\end{tabular}
\end{table}

\subsection{Multiplicity ablation and AUC-controlled comparison}
In a separate controlled benchmark the mean \textsc{Herwig} quark-fraction biases are $+0.14321$ for all five observables, $+0.07683$ after removing explicit multiplicity inputs, and $+0.08556$ for total multiplicity alone. The full and no-count \textsc{Herwig} AUCs are approximately 0.8007 and 0.7847. A score-noise control reducing discrimination of the full-feature classifier yields a bias of $+0.12852$ (Herwig AUC about 0.7740). Thus the observed advantage of the no-count model is not reproduced simply by worsening the classifier's AUC. Because score noise does not match the full ROC shape or score distributions, this comparison is not a strict causal identification of multiplicity.
\begin{figure}[h]
\centering\includegraphics[width=\columnwidth]{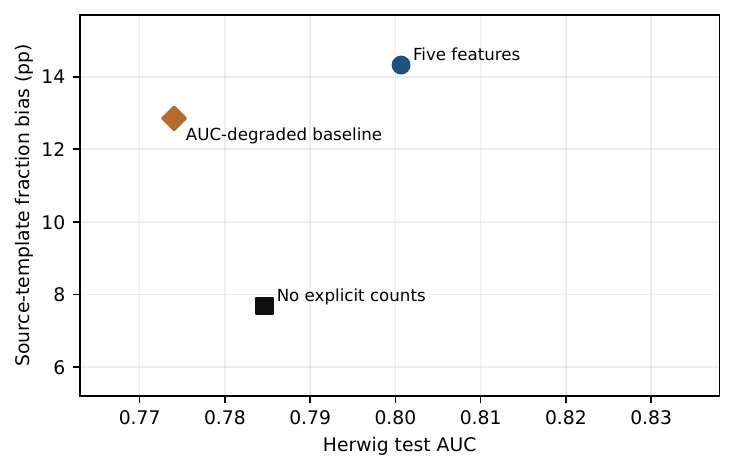}
\caption{Test AUC against mixture-fraction bias for the five-feature model, its no-explicit-count ablation and the discrimination-degraded control; $f_0=0.50$. Values average two held-out evaluation directions.}\label{fig:auc}
\end{figure}

\subsection{Held-out confirmation of multiplicity transport}
A previously frozen count-transport model was evaluated on unused event files. The mean \textsc{Herwig} population biases are $+0.14522$ for unmodified source templates, $+0.07368$ after total-count transport, $+0.06506$ after joint total/charged-count transport, and $+0.00087$ with direct target templates. Both new evaluation directions pass the predefined joint-transport bias-reduction criterion. Relative to the corresponding \textsc{Pythia} source-control baselines, the fraction of \emph{excess bias} removed is 60.18\% and 54.61\%.
\begin{table}[h]
\caption{Previously unseen event-file evaluation at $f_0=0.50$ (quark-fraction bias in percentage points). Target-template values are truth-labelled oracle comparators.}\label{tab:folds}
\centering\begin{tabular}{lrr}\toprule
 & Evaluation A & Evaluation B\\\midrule
Source templates & +14.49 & +14.55\\
Total-count transport & +7.17 & +7.56\\
Joint-count transport & +6.23 & +6.78\\
Target templates & $-0.46$ & +0.63\\
\bottomrule\end{tabular}
\end{table}
\begin{figure}[h]
\centering\includegraphics[width=\columnwidth]{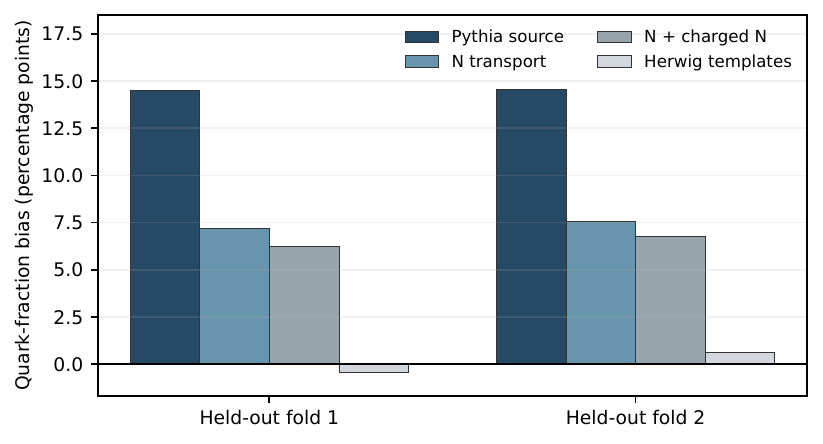}
\caption{Independent event-file confirmation with analysis settings frozen. The methods differ in the truth-label information they require.}\label{fig:transport}
\end{figure}

The gluon class-conditional score-template total-variation distance falls from approximately 0.204 to 0.103 under count transport, while the quark distance changes from roughly 0.027 to 0.032. The asymmetry is consistent with count-associated gluon modelling differences \emph{in this simulation}, although the physical cause remains unresolved and residual shape differences persist.

\subsection{Multi-observable comparison and disjoint event validation}\label{sec:holdout}
In the original paired test with 3,000 source labels per class, the mean absolute error (MAE) on a \textsc{Herwig} mixture with $f_0=0.50$ is 16.50 percentage points for the classifier-score likelihood and 7.30 points for the three-observable bin average. Using the same jets, the $p_{\rm T}^D$-only likelihood gives a smaller MAE of 4.57 points, compared with 9.33 for a composite likelihood built from all three observable marginals. In the matching-generator \textsc{Pythia} sample, the score-based likelihood has the smallest MAE (2.14 points at $f_0=0.50$).

\begin{figure}[h]
\centering\includegraphics[width=\columnwidth]{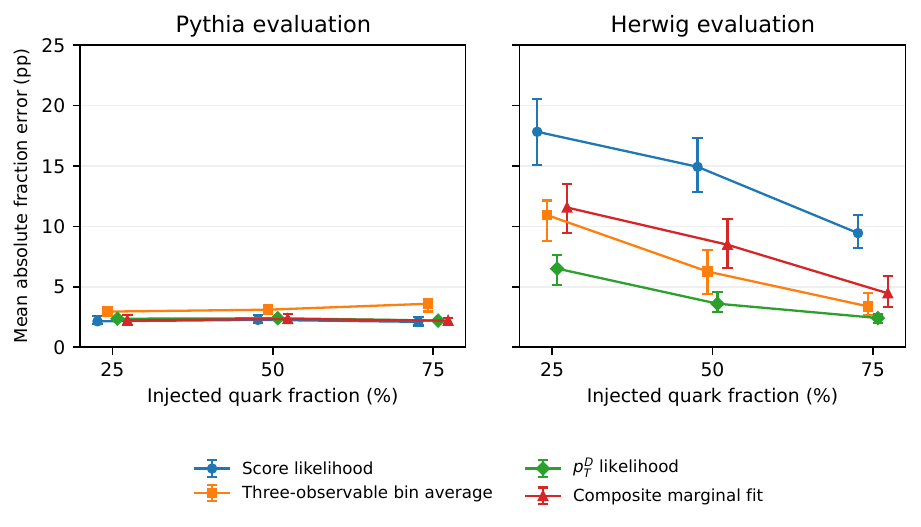}
\caption{Mean absolute fraction-estimation error on the additional EnergyFlow event pool. Error bars span the three fixed source-template replicas from minimum to maximum. The $p_T^D$ likelihood retains the lowest mean error among the shown methods on the \textsc{Herwig} mixtures.}\label{fig:holdout}
\end{figure}

The ranking of the multi-observable average relative to the $p_{\rm T}^D$-only likelihood was then checked on disjoint public event indices 100,000--199,999 for both generator families. Across the three frozen source-template replicas, the mean \textsc{Herwig} MAEs at $f_0=0.50$ are 14.92, 6.26, 3.61 and 8.48 points for the score likelihood, three-observable bin average, $p_{\rm T}^D$ likelihood and composite marginal fit, respectively. The paired multi-observable minus $p_{\rm T}^D$ mean absolute-error differences are $+1.48$, $+3.02$ and $+3.47$ points, all in the same direction. The three-observable method is evaluable in all 3,600 conditional mixtures. In the original paired sample, the three-observable bin average also has smaller MAE than the same-input composite marginal likelihood at $f_0=0.50$ (7.30 versus 9.33 pp); the conditional paired MAE difference is $-2.04$ pp with bootstrap interval $[-2.44,-1.62]$ pp. The $p_{\rm T}^D$-only fit nevertheless gives a smaller error. Table~\ref{tab:obscompare} and Fig.~\ref{fig:holdout} show the frozen ranking across injected fractions.

\begin{table}[h]
\centering\small
\caption{Mean absolute error in percentage points on additional, disjoint simulated evaluation events. Means are over three source-template replicas, each with 200 conditional mixtures per fraction.}\label{tab:obscompare}
\begin{tabular}{lrrrr}\toprule
& \multicolumn{4}{c}{Source-template estimator}\\
Target / $f_0$ & Score LL & $p_T^D$ LL & Bin avg. & Comp. LL\\\midrule
Pythia / 0.50 & 2.27 & 2.40 & 3.11 & 2.35\\
Herwig / 0.25 & 17.82 & 6.51 & 10.93 & 11.56\\
Herwig / 0.50 & 14.92 & 3.61 & 6.26 & 8.48\\
Herwig / 0.75 & 9.44 & 2.42 & 3.39 & 4.47\\
\bottomrule\end{tabular}
\end{table}

The added events reproduce the advantage of the single $p_{\rm T}^D$ likelihood over the multi-observable average under the tested \textsc{Pythia}-to-\textsc{Herwig} transfer. The aggregate $p_{\rm T}^D$ MAE across the three \textsc{Herwig} mixture fractions is 4.18 points, versus 6.86 points for the three-observable average. Reusing the same generator families limits extrapolation to independent shower settings; the source-observable ranking should therefore be considered empirical within this benchmark.

\begin{figure}[H]
\centering\includegraphics[width=\columnwidth]{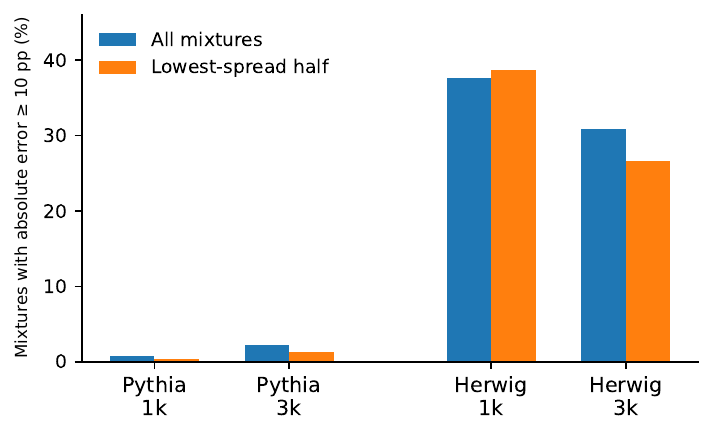}
\caption{Frequency of absolute quark-fraction errors of at least ten percentage points, in all conditional mixtures and in the lowest-spread half. The samples pool $f_0=0.25,0.50,0.75$ (600 mixtures per generator and template budget) and reuse finite jet pools.}\label{fig:spread}
\end{figure}

\newpage

For the multi-observable bin averages, {the population standard deviation of the three observable-specific bin-average estimates was also recorded} (Fig.~\ref{fig:spread}). In the \textsc{Herwig} sample the Spearman correlation between spread and absolute mixture error is $0.005$ at 1,000 labels per class and $0.139$ at 3,000, pooling three injected fractions (600 conditional toys per budget). Among the lowest-spread half, {116/300 (38.7\%) and 80/300 (26.7\%) of toys, respectively}, still have absolute error of at least ten percentage points. Thus small inter-observable disagreement does not reliably rule out a large fraction error in this sample.

\subsection{Finite-template uncertainty and the label budget}
On another held-out event set, cross-shower source-template biases of $+0.1407$ and $+0.1463$ occur in the two \textsc{Herwig} files for the primary model; direct target-template means differ from the injected fraction by $-0.0054$ and $+0.0036$. In 250 conditional pseudo-experiments per primary cell, template-aware nominal-95\% interval coverage improves over template-fixed intervals from 94.0\% to 96.8\% and from 89.2\% to 92.0\%.

The label-budget evaluation varies the number of truth-labelled target jets \emph{per class} between 100 and 3,000, using three correlated classifier seeds, both shower models, two files, three injected fractions and 100 toys per configuration (180 configurations and 18,000 toy records). It \emph{reuses} the event files of the preceding finite-template study, and should not be treated as a blind confirmation. Table~\ref{tab:budget} reports mean interval coverage and full interval widths; the retrospective numerical audit reproduces all 180 result cells.
\begin{table}[H]
\caption{Approximate finite-template-aware nominal-95\% interval audit. Each budget contains 36 configurations with 100 conditional toys each. Interval widths are given in percentage points. The minimum is taken over 36 cells and, as an order statistic, cannot establish systematic undercoverage on its own.}\label{tab:budget}
\centering\begin{tabular}{rrrr}\toprule
Labels/class & Mean cover. & Minimum & Mean width\\\midrule
100 & 96.17\% & 92\% & 24.22\\
250 & 95.56\% & 90\% & 16.78\\
500 & 95.28\% & 91\% & 13.82\\
1,000 & 94.50\% & 90\% & 12.20\\
3,000 & 94.64\% & 88\% & 10.96\\
\bottomrule\end{tabular}
\end{table}
\begin{figure}[H]
\centering\includegraphics[width=\columnwidth]{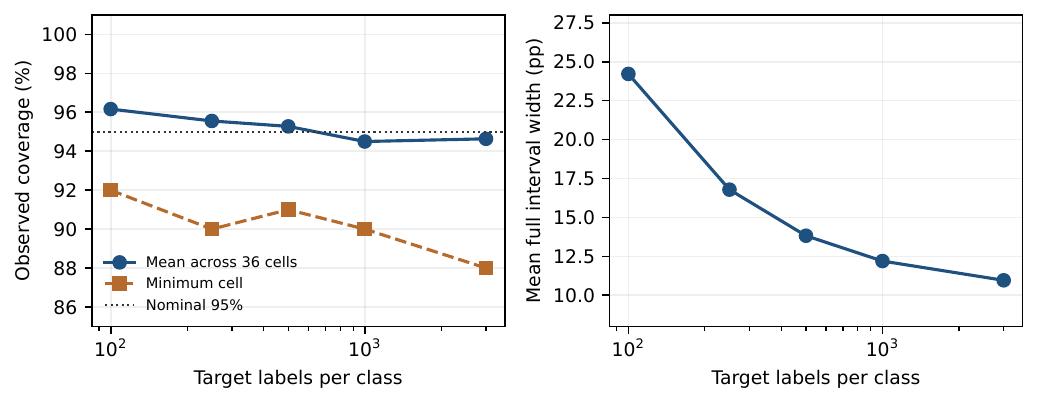}
\caption{Empirical coverage (mean and minimum of 36 cells per budget) and mean full interval width. Dotted line: nominal 95\% coverage. Correlated event pools limit interpretation of frequentist fluctuations across cells.}\label{fig:budget}
\end{figure}

Figure~\ref{fig:budget} shows the full 180-cell scan, with mean coverage over the 36 cells at each budget ranging from 94.50\% to 96.17\%. Since the pseudo-experiments share event pools, the 18,000 records cannot be treated as independent trials when calculating a binomial uncertainty on the overall mean.

\begin{figure}[H]
\centering\includegraphics[width=\columnwidth]{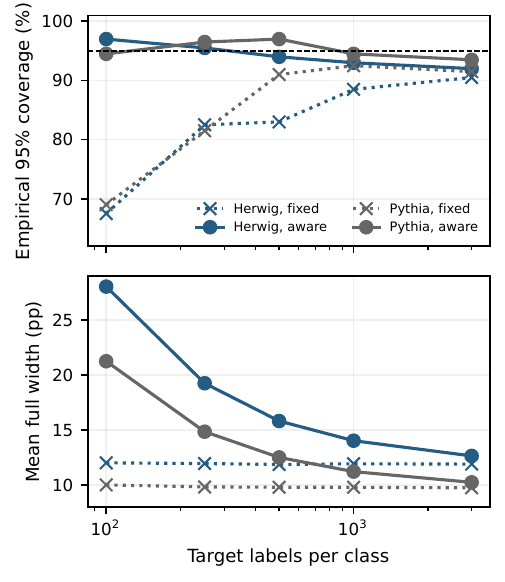}
\caption{Small-template sensitivity in four primary evaluation cells (two generator domains, two files, injected $f_0=0.50$; one classifier seed). The template-fixed interval neglects fluctuations in the truth-labelled target templates; the approximate aware interval includes them. Data reuse and finite pseudo-experiment numbers restrict coverage claims.}\label{fig:primarycover}
\end{figure}

The effect of template uncertainty at small label budgets is shown in Fig.~\ref{fig:primarycover}. With only 100 truth-labelled jets per class and $f_0=0.50$, the primary model's two \textsc{Herwig} samples give template-fixed interval coverage of 67\% and 68\%, compared with 97\% in both samples when template uncertainty is included. The corresponding \textsc{Pythia} cells give 70\% and 68\% without the correction, compared with 93\% and 96\% after it. Finite-template fluctuations account for additional uncertainty in the fit~\cite{BarlowBeeston1993}.

\section{Prospective tune and shower variations}\label{sec:crossconfig}
\subsection{Predeclared observable-ranking test}
The three source-to-target comparisons use common pseudo-mixtures for both estimators and the fixed analysis protocol of Sec.~\ref{sec:frozen}. Table~\ref{tab:newprimary} reports the primary fraction $f_0=0.50$. Contrary to the prediction of $\Delta_{\rm MAE}<0$ in every transfer, the score likelihood outperforms the $p_{\rm T}^D$ likelihood for Var2+\,$\to$\,VINCIA ($\Delta_{\rm MAE}=+3.58$ percentage points), while Central\,$\to$\,Var2+ gives $-0.82$ points and Central\,$\to$\,Var2$-$ gives $+1.53$ points. Only the Var2+\,$\to$\,VINCIA conditional interval excludes zero, in the direction \emph{opposite} to the predeclared prediction.

\begin{table}[h]
\centering\footnotesize
\caption{Primary frozen $13\,\mathrm{TeV}$ transfer results, $f_0=0.50$ and 200 paired mixtures per configuration. Errors and differences are in percentage points; the 95\% intervals resample finite source and evaluation pools. Negative $\Delta_{\rm MAE}$ favours $p_{\rm T}^D$. Central\,$\to$\,VINCIA is a later exploratory comparison.}\label{tab:newprimary}
\setlength{\tabcolsep}{3.3pt}
\begin{tabular}{lrrr}
\toprule
Source $\to$ target & Score MAE & $p_T^D$ MAE & $\Delta_{\rm MAE}$\\
\midrule
Var2+ $\to$ VINCIA & 3.48 & 7.06 & $+3.58$\\
Central $\to$ Var2+ & 11.06 & 10.24 & $-0.82$\\
Central $\to$ Var2$-$ & 12.70 & 14.23 & $+1.53$\\
\midrule
Central $\to$ VINCIA$^\dagger$ & 15.57 & 17.49 & $+1.92$\\
\bottomrule
\end{tabular}
\par\vspace{2pt}{\raggedright\scriptsize $^\dagger$Post-hoc; excluded from the predeclared gate.\\
{Conditional 95\% intervals for the three primary comparisons followed by the exploratory comparison, in table order:} $[+1.30,+6.67]$, $[-3.25,+1.38]$, $[-1.66,+4.63]$, and $[-0.38,+4.05]$ pp.\par}
\end{table}

\begin{figure}[H]
\centering\includegraphics[width=\columnwidth]{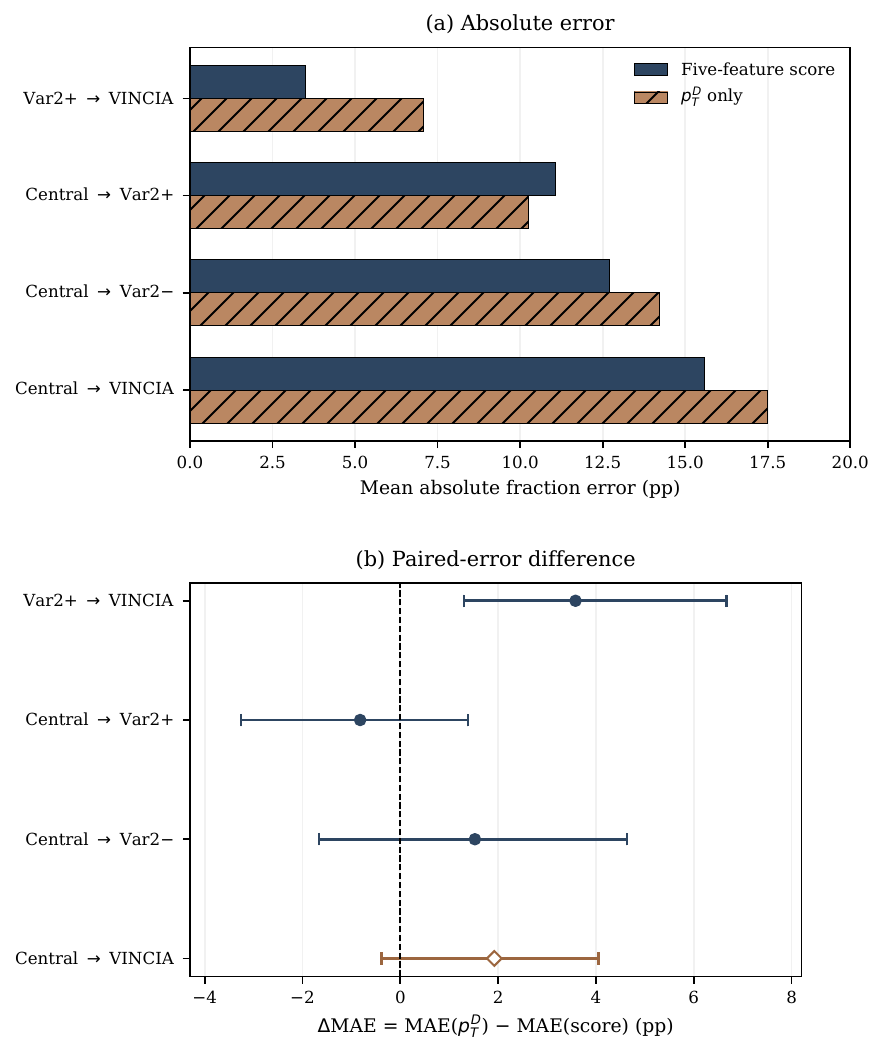}
\caption{Absolute fraction errors and paired differences at $f_0=0.50$ for the $13\,\mathrm{TeV}$ configurations. The first three rows belong to the original frozen primary test. Central\,$\to$\,VINCIA (open diamond) is exploratory. Intervals are obtained from 120 conditional bootstrap replicates of the finite event pools.}\label{fig:crossmae}
\end{figure}

The frozen Central\,$\to$\,Central control has MAEs 1.45 pp (score) and 1.82 pp ($p_{\rm T}^D$); the Var2+\,$\to$\,Var2+ control has 1.99 and 1.96 pp. The transfer errors are therefore much larger than those of matched templates in these particular samples. {At the other injected fractions,} the Var2+\,$\to$\,VINCIA score fit has smaller MAE at $f_0=0.25$ and 0.75 as well, while Central\,$\to$\,Var2$\pm$ yields mixed rankings (\ref{app:allfractions}).

\subsection{Signed biases and the exploratory central-to-VINCIA comparison}
A post-hoc comparison uses Central source templates and the existing VINCIA evaluation jets without generating more events. It exactly reproduces the archived central-source classifier score-bin boundaries, training AUC and matching-source control before evaluating the new transfer. The Central\,$\to$\,VINCIA errors at $f_0=0.50$ are $15.57$ and $17.49$ points for the score and $p_{\rm T}^D$ fits, respectively; $\Delta_{\rm MAE}=+1.92$ pp has a pool-bootstrap interval $[-0.38,+4.05]$ pp. Its estimated mean quark fractions are 0.344 and 0.325 for an injected 0.500 mixture, showing negative biases for both observables.

\begin{figure}[h]
\centering\includegraphics[width=.90\columnwidth]{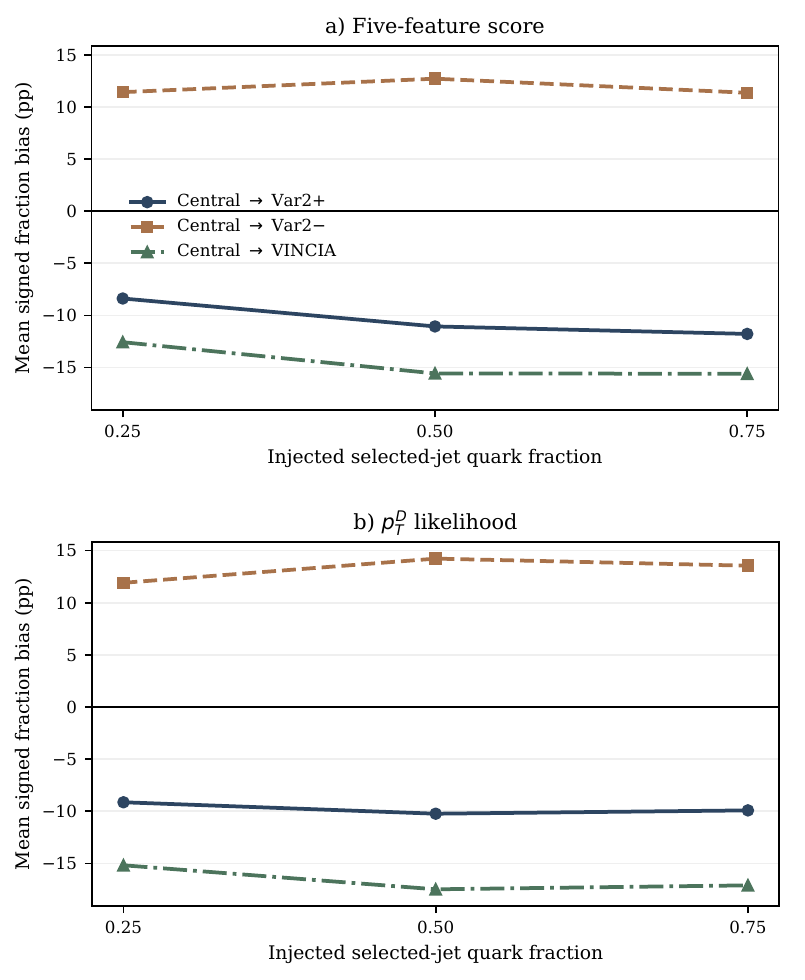}
\caption{Mean \emph{signed} fitted-fraction bias using Central A14 source templates on three target configurations. Central\,$\to$\,Var2$\pm$ are from the frozen test; Central\,$\to$\,VINCIA is exploratory. The two Var2 variations shift the fitted fractions in opposite directions. The samples use independently generated hard events; the plotted biases do not define a calibrated tune-uncertainty envelope.}\label{fig:signedbias}
\end{figure}

The source-to-target bias changes sign across the Var2 variants: at $f_0=0.50$ the Central\,$\to$\,Var2+ score fit has signed bias $-11.06$ pp, whereas Central\,$\to$\,Var2$-$ has $+12.70$ pp. The corresponding $p_{\rm T}^D$ biases are $-10.24$ and $+14.23$ pp. Central\,$\to$\,VINCIA gives biases $-15.57$ and $-17.49$ pp, beyond the negative Var2+ point estimates. The two Var2 variants alone do not define a systematic-uncertainty envelope, and the distinct VINCIA shower tune prevents identifying this difference with a single changed QCD parameter.

\subsection{Jet transverse-momentum sensitivity}\label{sec:ptsensitivity}
The broader $13\,\mathrm{TeV}$ acceptance permits a kinematic check of whether
$p_{\rm T}^{D}$ responds to the jet transverse-momentum spectrum rather than
only to the shower configuration. Keeping the original trained classifiers,
source-bin boundaries and mixture-fit procedure, we repeated the comparisons
with $250\le p_{\rm T}^{\rm jet}<300\,\mathrm{GeV}$ and, separately, after
class-conditional matching of the quark and gluon jet-$p_{\rm T}$ spectra.
The matching reference was defined from the training partitions alone.

For Var2+\,$\to$\,VINCIA at $f_0=0.50$, the score and $p_{\rm T}^{D}$
likelihoods have mean absolute errors of $2.08$ and $6.53$ percentage
points in the restricted window, and $3.55$ and $7.05$ points after
spectrum matching. In the latter comparison,
$\Delta_{\rm MAE}=+3.50$ percentage points, with a conditional
finite-pool bootstrap 95\% interval of $[+0.64,+5.36]$ points.
The numerical estimator ordering is also retained in both
Central\,$\to$\,Var2 variations and the exploratory
Central\,$\to$\,VINCIA transfer (\ref{app:ptsensitivity}).
Thus, the broad accepted $p_{\rm T}^{\rm jet}$ range alone does not explain
the different observable rankings in these comparisons. In this post-hoc analysis, the narrower selection changes the accepted-jet
population, class-conditional matching uses simulated flavour labels, and
the bootstrap trials reuse finite jet pools.

\subsection{Interpretation of configuration dependence}
The public $14\,\mathrm{TeV}$ study and the prospectively generated $13\,\mathrm{TeV}$ study are deliberately different tests: they use different hard processes, kinematic acceptance, generator versions, classifier fits and score histograms. The first reveals a large advantage for the $p_{\rm T}^D$ observable under one Pythia-to-Herwig transfer; the second rejects the proposed extension of that advantage to every selected A14/VINCIA transfer. Attribution to a particular shower component would require a separately controlled variation of hard events and physics parameters.

\begingroup\color{black}
\section{Generator transfer and template calibration at 13 TeV}\label{sec:extensions}
\subsection{Pythia-to-Herwig transfer in 1,000-jet mixtures}\label{sec:herwigfull}
We compared Central \textsc{Pythia} templates with 32 independently seeded \textsc{Herwig}\,7.3 batches of 2,000 events each. The Herwig card generated $pp\to\mu^+\mu^-j$ with its own matrix-element selection and an NNPDF2.3 LO QED parton distribution from the same family as the Pythia reference. We applied the leading-jet acceptance and recoil-match requirements of Sec.~\ref{sec:generator}. After selection, the 64,000 events yielded 10,309 light-quark candidates and 1,270 gluon candidates. We excluded 916 heavy-quark candidates. Two of the retained jets carried non-unit weights.

We used the Central Pythia classifier, source templates and 12 source-defined bins. At each injected fraction, we drew 200 paired mixtures of 1,000 jets, sampling uniformly without replacement within each target class for each mixture. Both estimators used the same jets. For each draw, we normalized the selected event weights separately in each class to its injected jet count. We obtained pointwise 95\% percentile intervals for the paired MAE differences from 120 class-stratified resamples of the source-template and target pools, drawing 24 paired mixtures per resample and holding the classifier and bin edges fixed.

\begin{table}[h]\color{black}\centering
\caption{Central Pythia templates applied to 13 TeV Herwig recoil candidates in 1,000-jet mixtures. MAEs and differences are in percentage points. Negative differences favour $p_{\rm T}^D$.}
\label{tab:herwigfull}
\begin{tabular}{rrrrc}\toprule
$f_0$ & Score & $p_{\rm T}^D$ & Difference & 95\% interval \\ \midrule
0.25 & 10.80 & 6.97 & $-3.83$ & $[-6.62,-1.15]$ \\
0.50 & 8.67 & 5.51 & $-3.16$ & $[-5.82,-1.03]$ \\
0.75 & 4.44 & 3.16 & $-1.28$ & $[-3.04,+1.06]$ \\ \bottomrule
\end{tabular}
\end{table}

At the two lower fractions, the paired intervals lie below zero (Table~\ref{tab:herwigfull}). At 75\%, the point estimate also favours $p_{\rm T}^D$, but the interval admits either ordering. {The intervals are conditional on the source training and the two generator configurations, with flavour labels derived from the accepted Born-recoil candidates and no independent calibration of physical jet flavour.}

\subsection{Calibration with mixed control samples}\label{sec:mixedcontrol}
For the \textsc{Pythia} tune and shower transfers of Sec.~\ref{sec:crossconfig}, we tested whether two target control samples with different externally specified quark fractions can calibrate the class templates without per-jet flavour labels in the fit. For each observable, we retained the source classifier or $p_{\rm T}^D$ and the 12 source-template bin boundaries. We constructed two disjoint target control samples of 500 jets each, with known postselection fractions $f_1=0.20$ and $f_2=0.80$, using generator labels in the target template partition. {Within each transfer, both observables use the same control samples, and the control likelihood depends only on their histograms $C_{jb}$ and known compositions.} We maximized
\begin{equation}
 \sum_{j,b}C_{jb}\log[f_jq_b+(1-f_j)g_b]
 +\tfrac12\sum_b(\log q_b+\log g_b)
\end{equation}
over normalized class histograms, where the second term keeps the fitted bin probabilities positive. The two rows $(f_j,1-f_j)$ are linearly independent. Their differing compositions identify the two templates in the population limit under the assumption that the two controls and evaluation mixtures share target class-conditional shapes. We then used the fitted templates in Eq.~\eqref{eq:likelihood}.

For each transfer and injected fraction, we used 200 paired evaluation mixtures of 1,000 jets from the disjoint target evaluation partition, with the same jets for the source-template and mixed-control fits. The resampling intervals for their MAE difference use 200 class-stratified pool resamples, 24 paired pseudo-mixtures per resample, and refit the controls in each resample. The classifier, bin edges and control compositions are held fixed. The same-generator bootstrap preserves the shared events in the source and control templates.

\begin{table}[H]
\color{black}
\centering
\caption{Mixed-control calibration at $f_0=0.50$. Each cell shows source-template MAE $\to$ calibrated MAE, followed by the paired 95\% pool-bootstrap percentile interval for calibrated minus source-template MAE. All entries are in percentage points.}
\label{tab:mixedcontrol}

\begin{tabular}{lcc}
\toprule
Transfer & Score & $p_{\rm T}^D$ \\
\midrule

Central$\to$Central &
\shortstack{$1.38\to1.92$\\$[-1.25,+3.65]$} &
\shortstack{$1.67\to3.39$\\$[-1.58,+6.12]$} \\
\addlinespace

Central$\to$Var2+ &
\shortstack{$11.12\to2.19$\\$[-11.84,-3.08]$} &
\shortstack{$10.28\to4.35$\\$[-10.25,-0.25]$} \\
\addlinespace

Central$\to$Var2$-$ &
\shortstack{$12.96\to6.48$\\$[-11.24,-2.23]$} &
\shortstack{$13.84\to2.17$\\$[-15.19,-6.22]$} \\
\addlinespace

Central$\to$VINCIA &
\shortstack{$15.14\to1.49$\\$[-15.65,-8.91]$} &
\shortstack{$17.64\to1.57$\\$[-18.73,-9.93]$} \\
\addlinespace

Var2+$\to$VINCIA &
\shortstack{$3.66\to3.50$\\$[-3.96,+5.89]$} &
\shortstack{$7.29\to4.06$\\$[-8.32,+5.19]$} \\

\bottomrule
\end{tabular}
\end{table}

The largest MAE reductions occurred for Central$\to$VINCIA, where both estimators reached an MAE below $1.6\,\mathrm{pp}$ at $f_0=0.50$ (Table~\ref{tab:mixedcontrol}). At the same fraction, both estimators improved in the Central$\to$Var2+ and Central$\to$Var2$-$ transfers, while the paired intervals for Var2+$\to$VINCIA span zero. The same-generator comparison illustrates the finite-statistics cost of inferring two templates from mixed control samples when the original class templates already describe the target. At $f_0=0.75$, both calibrated estimates have larger MAE for Var2+$\to$VINCIA. The reproducibility files give the full fraction scan.

{In these pseudo-experiments, the control compositions are known exactly and the class-conditional shapes are shared by construction.} Application to collision data would require independently constrained postselection fractions, a check of shape transfer between control and signal selections, and propagation of uncertainties in both. {The observed MAE reductions are conditional on these assumptions.}

\endgroup
\section{Relation to previous work}\label{sec:prior}
{Shulha and Budkouski extracted flavour composition using discriminator templates~\cite{ShulhaBudkouski2020} and subsequently studied quark, gluon and unidentified-jet fractions in simulation (the same authors, transliterated Shulga and Budkovsky in that journal)~\cite{Shulga2023}. Shulha proposed averaging bin-by-bin solutions across multiplicity, minor axis and $p_{\rm T}^D$, and interpreting the systematic component of the uncertainty for a sufficiently complete set of observables as a lower bound on theoretical uncertainty~\cite{Shulha2024}. Our same-jet controls vary the estimator at fixed inputs and vary the inputs at fixed likelihood. The low-spread diagnostic uses only the dispersion of three observable-level means. Large errors in its lowest half are compatible with a common shift of all three estimates and do not test the full uncertainty prescription.}

{Komiske, Metodiev and Thaler compared extracted fraction errors across individual observables and learned discriminants at $14\,\mathrm{TeV}$ in the same 500--550 GeV jet window~\cite{KMT2018}. Their jet-topic construction infers mixture composition from samples of different purity~\cite{MetodievThaler2018}. It was subsequently applied to central and forward jets in CMS open data under assumptions about sample independence and irreducibility~\cite{Komiske2022}. Baro\v{n}, Seymour and Si\'{o}dmok used the change in flavour composition with collision energy to separate quark and gluon properties~\cite{Baron2024}. In our study, we set the quark fraction after jet selection and keep the labelled source templates fixed when changing the simulation model.}

{CMS studied multiplicity, jet width along the minor axis and momentum sharing for tagging~\cite{CMSQG2013}, and measured generalized angularities in quark- and gluon-enriched samples~\cite{CMSAngularities}. Generator dependence and the sensitivity of tagging to shower and hadronization choices were established in Refs.~\cite{Gras2017,Barnard2017,Butter2023}. In their fraction study, Gambhir et al.~\cite{Gambhir2025} obtained quark fractions of 0.296 and 0.336 with large and small particle flow networks, respectively, for an injected 0.50 in uncalibrated \textsc{Herwig} samples. After classifier-based reweighting, only the smaller network recovered both injected fractions within two quoted standard errors. Our unmodified score templates give a bias of the opposite sign at 0.50. The fits use different score constructions, so the sign change alone does not identify its cause. Our paired comparisons isolate the effect of replacing the score by $p_{\rm T}^D$ at fixed likelihood and test that choice across three specified transfers.}

{INFERNO trains a summary statistic to reduce the expected uncertainty on a parameter of interest in the presence of specified nuisance parameters~\cite{Inferno}. Our classifier is trained for flavour discrimination, and its fraction error is measured after training. Ghosh and Nachman showed that decorrelating a classifier from a chosen modelling variation can shrink the apparent theory uncertainty while leaving substantial sensitivity to other modelling effects~\cite{GhoshNachman}. The improvement observed after removing count features therefore reflects sensitivity to the particular generator transfer, rather than a calibrated theoretical uncertainty.}

\section{Discussion}\label{sec:discussion}
From Eq.~(7), the first-order fraction bias depends on the projection of the template mismatch onto the source quark--gluon separation. AUC only tests rank ordering and therefore does not determine that projection. In the public benchmark, high constituent multiplicity sensitivity accompanies a large fraction bias; {retraining without explicit count features} and truth-labelled multiplicity transport reduce its size without fully correcting the remaining within-multiplicity score differences. The strong variation of the bias with $f_0$ further precludes treating transfer mismatch as a single universal offset.

When comparing the two simulation settings, we find that the $p_{\rm T}^D$ likelihood gives a smaller MAE than both the classifier-score likelihood and the three-observable average in the EnergyFlow \textsc{Pythia}--\textsc{Herwig} samples, including on the disjoint evaluation events. In the new Pythia tune/shower test, that order reverses or becomes statistically unresolved. {At $f_0=0.50$ the point-estimate ordering persists after the restricted-window and} $p_{\rm T}$-matched sensitivity checks of Sec.~\ref{sec:ptsensitivity}. This is a configuration-dependent effect, not evidence that a classifier score is intrinsically inferior to a substructure observable. The Central\,$\to$\,VINCIA analysis is explicitly post-hoc and is informative about bias direction but cannot alter the frozen primary result.

These measurements are made on generator-associated flavour labels, with no detector response or collision-data calibration. The $14\,\mathrm{TeV}$ truth-labelled multiplicity transport is a diagnostic rather than a data-only correction. The finite-template interval checks are conditional on the studied pools; their bootstrap or pseudo-experiment confidence levels are not coverage guarantees for unmodelled generator differences. \textcolor{black}{{The predeclared $13\,\mathrm{TeV}$ comparisons vary tunes and showers within \textsc{Pythia}, with independently generated hard events and separate VINCIA tune settings, whereas the Herwig transfer in Sec.~\ref{sec:herwigfull} also relies on provisional recoil labels and uses independently generated hard events.}} A short set of tune variations must not be interpreted as a complete experimental modelling-uncertainty envelope. The quoted absolute bias magnitudes therefore apply to the particular fit, acceptance and templates described in the paper.

\section{Conclusions}
A quark--gluon discriminator with useful AUC can give a substantially biased flavour fraction when templates are transferred between simulation models. In the public high-$p_{\rm T}$ benchmark, a Pythia-trained score fit on Herwig pseudo-data overestimates a 50\% quark mixture by 14.14 percentage points. Count-sensitive controls reduce the bias, while finite-template-aware intervals improve conditional coverage at limited reference statistics.

Matched-input estimator comparisons and an additional public-event holdout show that the $p_{\rm T}^D$ likelihood performs better than the trained score for that particular Pythia--Herwig transfer. A subsequent frozen $13\,\mathrm{TeV}$ test across A14 tune and VINCIA shower configurations rejects the predicted generality of this ranking: it is reversed in the Var2+\,$\to$\,VINCIA test and not consistently supported by the two Central\,$\to$\,Var2 comparisons. Central\,$\to$\,VINCIA also produces substantial negative biases for both observables in an exploratory same-nominal-tune comparison. Restricting or matching the jet-$p_{\rm T}$ spectrum does not change these numerical rankings. For a given measurement, fraction estimators should be tested across the relevant modelling variations, as neither the source AUC nor a single transfer is sufficient to establish their robustness.

\textcolor{black}{Target control samples of known composition substantially reduce the fraction error in several production transfers. {The gain varies with the transfer and mixture composition, partly because estimating the templates from finite control samples introduces additional statistical error.} For the 13 TeV Central-to-Herwig transfer, the paired MAE intervals favour $p_{\rm T}^D$ at 25\% and 50\% quark fractions. {At 75\%, however, the paired interval includes zero.}}

\section*{Acknowledgments}

The author acknowledges the use of ChatGPT (OpenAI, GPT-6.2) for assistance with code review, manuscript editing, and improvements to the clarity, structure, and wording of the text. The author takes full responsibility for the scientific content, methodology, results, and conclusions presented in this work.

\newcommand{\compendiumdoi}{10.5281/zenodo.24841356}
\providecommand{\compendiumdoi}{}
\section*{Data and code availability}
The $14\,\mathrm{TeV}$ Pythia and Herwig jets are the public EnergyFlow
datasets~\cite{EFdatasetP,EFdatasetH}, which are not duplicated in the
archive and should be retrieved from their original records.

The code, data and results supporting this work are archived on Zenodo
(version~1.0.0, \href{https://doi.org/10.5281/zenodo.24841356}{doi:10.5281/zenodo.24841356}).
The archive contains the $13\,\mathrm{TeV}$ accepted-jet feature arrays; the
generator source and cards, including the Herwig cards and selected candidate
records for all 32 batches; the analysis code for the paired estimator
comparison and the mixed-control calibration; derived-feature arrays for the
additional public-event holdout; the frozen protocols; the numerical results
behind the tables and figures; and checksums for all files.

A replay from the $13\,\mathrm{TeV}$ feature arrays with NumPy~2.3.5 and
scikit-learn~1.8.0 gives primary $\Delta_{\rm MAE}$ values of $+3.67$, $-0.69$
and $+1.25$\,pp, compared with $+3.58$, $-0.82$ and $+1.53$\,pp from the
archived fit reported in Table~5. The scikit-learn version used for the
production fit was not recorded, so exact numerical agreement is not expected.

\appendix
\section{Derivation and statistical interpretation}\label{app:math}
\subsection{The score derivative and its linearisation}
For normalized source templates $q_b,g_b$, the limiting expected log-likelihood is $Q(f)=\sum_b p_{{\rm T},b}(f_0)\log[g_b+f(q_b-g_b)]$. Its derivative is $Q'(f)=\sum_bp_{{\rm T},b}(f_0)\Delta_b/p_{{\rm S},b}(f)$, while $Q''(f)=-\sum_bp_{{\rm T},b}(f_0)\Delta_b^2/p_{{\rm S},b}(f)^2$. When the source is correctly specified, $Q'(f_0)=\sum_b\Delta_b=0$ and $-Q''(f_0)=\sum_b\Delta_b^2/p_{{\rm S},b}(f_0)$. Under a small mismatch $\delta_b$, $Q'(f_0)=\sum_b\delta_b\Delta_b/p_{{\rm S},b}(f_0)$. Keeping the first derivative in a root expansion yields Eq.~\eqref{eq:biaslinear}. The resulting projection along the likelihood score quantifies local misspecification rather than an AUC-based bound or a general theory uncertainty.

\subsection{{A numerical check of the bias expansion}}
{For each primary $13\,\mathrm{TeV}$ transfer we evaluated Eq.~\eqref{eq:biaslinear} post hoc for $p_{\rm T}^D$ at $f_0=0.50$. We used the original source-template edges and half-count smoothing. Target class probabilities are the unsmoothed evaluation-pool frequencies. We inserted the quark and gluon terms of $\delta_b=\tfrac12(q_{\rm T,b}-q_{\rm S,b})+\tfrac12(g_{\rm T,b}-g_{\rm S,b})$ separately, then maximized the full likelihood for that target mixture. In Table~\ref{tab:projection} the gluon term accounts for most of the projected Var2+ to VINCIA shift. Both class shapes contribute comparably in the two central-tune transfers. These values describe signed biases for the empirical template shapes, whereas the primary ranking is based on mean absolute errors over finite pseudo-mixtures.}
\begin{table}[h]
\centering\footnotesize
\caption{{Post-hoc signed $p_{\rm T}^D$ fraction shifts in percentage points at $f_0=0.50$. The first two numerical columns show the separate quark and gluon contributions to the linear approximation; the last gives the result of the full constrained fit.}}\label{tab:projection}
\begin{tabular}{lrrrr}\toprule
Source $\to$ target & Quark & Gluon & Sum & Full fit\\\midrule
Var2+ $\to$ VINCIA & $-1.90$ & $-5.22$ & $-7.12$ & $-7.08$\\
Central $\to$ Var2+ & $-5.34$ & $-4.86$ & $-10.20$ & $-10.25$\\
Central $\to$ Var2$-$ & $+6.81$ & $+6.51$ & $+13.32$ & $+14.07$\\\bottomrule
\end{tabular}
\end{table}

\subsection{Acceptance and mixture normalisation}
If $N_q,N_g$ hard events enter with fixed preselection proportions, accepted expected counts are $N_q\epsilon_q$ and $N_g\epsilon_g$. Normalising these contributions gives $f_{\rm acc}=f_{\rm pre}\epsilon_q/[f_{\rm pre}\epsilon_q+(1-f_{\rm pre})\epsilon_g]$. Conditioning templates on accepted jets is therefore mandatory when quoting a postselection flavour fraction. An inferential procedure that instead reports a hard-process fraction requires explicit unfolding of efficiencies and their model nuisance parameters. Differences in shower-dependent retention cannot simply be attributed to class-conditional score-shape differences.

\subsection{Bin inversion and finite-template pathologies}
For $h_b=fq_b+(1-f)g_b$, the inverse relation is $f=(h_b-g_b)/(q_b-g_b)$ when $q_b\ne g_b$. In a finite sample, denominator noise creates heavy tails and potentially unstable estimates. Data-dependent exclusion of weakly separated bins alters the target of the averaging procedure. The paired experiment consequently freezes source-only bin cuts and reports both bias/MAE and RMSE, which need not rank methods identically. The between-bin spread summarizes estimator dispersion but does not have the same frequentist interpretation as a profile-likelihood confidence set, particularly under fixed template mismatch.

\section{Fraction scans for the tune/shower test}\label{app:allfractions}
Table~\ref{tab:allfracs} gives mean absolute errors for every injected fraction. The three originally specified transfers and two matched-template controls contribute 3,000 paired pseudo-mixtures; the later Central\,$\to$\,VINCIA analysis contributes 600 more. The additional 600 are not counted in the primary hypothesis test.
\begin{table}[h]
\centering\footnotesize\setlength{\tabcolsep}{4.2pt}
\caption{Selected-jet fraction scans at $13\,\mathrm{TeV}$. Errors in percentage points. The last configuration is exploratory.}\label{tab:allfracs}
\begin{tabular}{lrrr}\toprule
Transfer / fraction $f_0$ & Score & $p_T^D$ & $\Delta_{\rm MAE}$\\\midrule
Var2+ $\to$ VINCIA / .25 & 4.40 & 7.50 & $+3.10$\\
\phantom{Var2+ $\to$ VINCIA} / .50 & 3.48 & 7.06 & $+3.58$\\
\phantom{Var2+ $\to$ VINCIA} / .75 & 1.96 & 5.18 & $+3.21$\\[2pt]
Central $\to$ Var2+ / .25 & 8.38 & 9.14 & $+0.76$\\
\phantom{Central $\to$ Var2+} / .50 & 11.06 & 10.24 & $-0.82$\\
\phantom{Central $\to$ Var2+} / .75 & 11.78 & 9.92 & $-1.86$\\[2pt]
Central $\to$ Var2$-$ / .25 & 11.41 & 11.91 & $+0.50$\\
\phantom{Central $\to$ Var2$-$} / .50 & 12.70 & 14.23 & $+1.53$\\
\phantom{Central $\to$ Var2$-$} / .75 & 11.35 & 13.55 & $+2.20$\\[2pt]
Central $\to$ Central / .25 & 1.25 & 1.78 & $+0.53$\\
\phantom{Central $\to$ Central} / .50 & 1.45 & 1.82 & $+0.38$\\
\phantom{Central $\to$ Central} / .75 & 1.39 & 1.79 & $+0.40$\\[2pt]
Var2+ $\to$ Var2+ / .25 & 1.64 & 1.64 & $-0.01$\\
\phantom{Var2+ $\to$ Var2+} / .50 & 1.99 & 1.96 & $-0.03$\\
\phantom{Var2+ $\to$ Var2+} / .75 & 2.24 & 2.49 & $+0.24$\\[2pt]
Central $\to$ VINCIA / .25 & 12.57 & 15.18 & $+2.62$\\
\phantom{Central $\to$ VINCIA} / .50 & 15.57 & 17.49 & $+1.92$\\
\phantom{Central $\to$ VINCIA} / .75 & 15.60 & 17.11 & $+1.51$\\\bottomrule
\end{tabular}
\end{table}

\section{Auxiliary single-score estimator comparison}\label{app:scoreonly}
The completed paired experiment uses one classifier score and a binwise fraction inversion, rather than the multi-observable comparison of Ref.~\cite{Shulha2024}. The tested inversion is
\begin{equation}\label{eq:binwise}
\widehat f_b=\frac{\widehat h_b-\widehat g_b}{\widehat q_b-\widehat g_b},\qquad
\widehat f_{\rm avg}=\frac{1}{|\mathcal B_*|}\sum_{b\in\mathcal B_*}\widehat f_b.
\end{equation}
A bin was retained if $|\widehat q_b-\widehat g_b|\ge0.004$ and its separation was at least two estimated source-template standard errors; at least two bins were required. These are study-specific stability cuts. Both estimators use twelve identical score bins, identical source templates and paired pseudo-mixtures of 1,000 jets, with 1,000 or 3,000 source-labelled templates per class and 200 pseudo-experiments per combination of target generator and injected fraction. The total is 2,400 paired toys, conditional on reused event pools.

\begin{table}[h]
\centering\small
\caption{Auxiliary score-only paired test at $f_0=0.50$. Bias and mean absolute error (MAE) in percentage points. The average uses inversion of score bins only, a restricted version of Shulha's multi-observable approach.}\label{tab:paired}
\begin{tabular}{lrrrr}\toprule
Target / labels & Bias ML & Bias avg. & MAE ML & MAE avg.\\\midrule
Pythia / 1k & $+0.77$ & $+0.18$ & 2.36 & 4.42\\
Pythia / 3k & $+0.74$ & $+0.35$ & 2.14 & 4.81\\
Herwig / 1k & $+15.81$ & $+13.58$ & 15.81 & 13.82\\
Herwig / 3k & $+16.50$ & $+14.89$ & 16.50 & 15.39\\
\bottomrule\end{tabular}
\end{table}
For the prespecified Herwig 3,000-label comparison, the mean paired difference in absolute error (average minus likelihood) is $-1.107$ percentage points, with conditional bootstrap 95\% limits $[-2.204,+0.005]$. The frozen two-percentage-point decision margin is not resolved. The exercise checks the implementation and its sensitivity to the loss function. Predicting target bias from the spread across multiplicity, minor axis and $p_{\rm T}^D$ is outside its scope.

\section{Jet transverse-momentum sensitivity}\label{app:ptsensitivity}
Table~\ref{tab:ptsensitivity} presents the supplementary
$p_{\rm T}^{\rm jet}$ sensitivity results at $f_0=0.50$.
Both checks use 200 conditional pseudo-mixtures per comparison.
The narrow selection uses $250\le p_{\rm T}^{\rm jet}<300\,\mathrm{GeV}$;
the separate common-$p_{\rm T}$ study matches the class-conditional
kinematic spectra over the full accepted range. The 95\% conditional
pool-bootstrap interval for the matched-spectrum Var2+\,$\to$\,VINCIA
estimator difference is $[+0.64,+5.36]$ percentage points; for the
narrow selection it is $[-1.37,+7.57]$ points. The latter does not
exclude zero. Both selections differ from the $500$--$550\,\mathrm{GeV}$ EnergyFlow phase space.

\begin{table}[h]
\centering\footnotesize\setlength{\tabcolsep}{4pt}
\caption{Post-hoc $13\,\mathrm{TeV}$ jet-$p_{\rm T}$ sensitivity
at $f_0=0.50$. Entries are score / $p_{\rm T}^{D}$
mean absolute errors, in percentage points.
$^\dagger$Exploratory transfer outside the frozen three-comparison gate.}
\label{tab:ptsensitivity}
\begin{tabular}{lrr}\toprule
Source $\to$ target & 250--300 GeV & Matched $p_{\rm T}$ \\\midrule
Var2+ $\to$ VINCIA & 2.08 / 6.53 & 3.55 / 7.05 \\
Central $\to$ Var2+ & 11.98 / 11.74 & 11.10 / 9.86 \\
Central $\to$ Var2$-$ & 11.92 / 13.83 & 13.03 / 14.34 \\
Central $\to$ VINCIA$^\dagger$ & 16.98 / 18.82 & 15.28 / 17.29 \\
\bottomrule\end{tabular}
\end{table}

\end{document}